\documentclass[aps,prl,reprint,amsmath,amssymb,superscriptaddress,floatfix]{revtex4-2}
\usepackage{graphicx,xcolor,microtype}
\usepackage{booktabs,hyperref}
\definecolor{teal}{RGB}{0,93,98}
\hypersetup{pdftitle={Parallel Electrical Programming of N Qubits in the Time of One},pdfauthor={Ramazan \c{S}ahin, Ahmet \c{C}i\c{c}ek, Zafer Artvin, Alpan Bek, Rasim Volga Oval{\i}, Mehmet Emre Ta\c{s}g{\i}n},colorlinks=true,linkcolor=teal,citecolor=teal,urlcolor=teal}
\newcommand{\ket}[1]{\lvert #1\rangle}
\newcommand{\bra}[1]{\langle #1\rvert}

\newcommand{\tr}{\operatorname{Tr}}
\newcommand{\paperlink}[2]{\href{https://doi.org/#1}{#2}}

\graphicspath{{figures/}}
\DeclareRobustCommand{\rev}[1]{{#1}}

\DeclareRobustCommand{\figrev}[1]{{\color{black}#1}}
\DeclareRobustCommand{\newtext}[1]{{\color{black}#1}}
\DeclareRobustCommand{\thisedit}[1]{{\color{black}#1}}
\DeclareRobustCommand{\added}[1]{{\color{black}#1}}
\DeclareRobustCommand{\moved}[1]{{\color{black}#1}}
\DeclareRobustCommand{\layeredit}[1]{{\color{black}#1}}
\DeclareRobustCommand{\introrev}[1]{{\color{black}#1}}
\DeclareRobustCommand{\fresh}[1]{{\color{black}#1}}

\DeclareRobustCommand{\abstractrev}[1]{{\leavevmode\color{black}#1}}
\DeclareRobustCommand{\bridgeedit}[1]{{\color{black}#1}}
\begin{document}
\setlength{\dbltextfloatsep}{10pt plus 2pt minus 2pt}
\lefthyphenmin=2\relax
\righthyphenmin=3\relax
\title{Parallel Electrical Programming of \texorpdfstring{$N$}{N} Qubits in the Time of One}
\author{Ramazan \c{S}ahin}
\affiliation{Department of Astronomy and Space Sciences, Faculty of Science, Atat\"urk University, Erzurum, T\"urkiye}
\affiliation{T\"urkiye National Observatories, 25050 Erzurum, T\"urkiye}
\author{Ahmet \c{C}i\c{c}ek}
\affiliation{Department of Nanoscience and Nanotechnology, Burdur Mehmet Akif Ersoy University, Burdur, T\"urkiye}
\author{Zafer Artvin}
\affiliation{Central Laboratory, Middle East Technical University, 06800 Ankara, T\"urkiye}
\author{Alpan Bek}
\affiliation{Department of Physics, Middle East Technical University, 06800 Ankara, T\"urkiye}
\author{Rasim Volga Oval{\i}}
\affiliation{Institute of Nuclear Sciences, Hacettepe University, 06800 Ankara, T\"urkiye}
\author{Mehmet Emre Ta\c{s}g{\i}n}
\email{metasgin@hacettepe.edu.tr}
\affiliation{Institute of Nuclear Sciences, Hacettepe University, 06800 Ankara, T\"urkiye}
\makeatletter
% Use the REVTeX affiliation numbers in a single, centered paragraph.
\let\originalaffilformat\frontmatter@above@affiliation@script
\def\frontmatter@above@affiliation@script{%
  \originalaffilformat
  \def\active@comma{,}%
  \leftskip=0pt plus 18pt\relax\rightskip=\leftskip
  \fontsize{8}{9.65}\selectfont\itshape
  \hyphenpenalty=10000\relax
  \spaceskip=2.17pt plus .3pt minus .47pt\relax%
  \let\affilgap\@empty
  \color{black}%
}
\def\@affil@script#1#2#3#4{%
  \ifnum#1>\z@
    \affilgap\def\affilgap{\hskip 1.05em\relax}%
    {\def\@thefnmark{#1}\@makefnmark}\nobreak\ignorespaces#3\unskip
    \@if@empty{#4}{}{\frontmatter@footnote{#4}}%
  \fi
}
\def\frontmatter@abstractwidth{490pt}
\makeatother
\begin{abstract}
\abstractrev{%
We show numerically how a single optical pulse can implement independently chosen gates on $N$ stationary qubits.
For equal gate durations, this reduces illumination time $N$-fold relative to sequential addressing.
Two static voltages per site tune quantum oscillators in the coatings of paired silver helices.
Fano interference shifts minima in the local density of optical states and controls the amplitudes and phases of two shared optical tones at each spin.
In a calibrated model of eight spins $5.70~\mu\mathrm{m}$ apart, one resonant $2~\mu\mathrm{s}$ pulse implements all 256 assignments of Hadamard and $T$ gates with a minimum single-spin average gate fidelity of $99.15\%$.
At $171~\mu\mathrm{m}$ spacing, four applications of a second $2~\mu\mathrm{s}$ waveform yield a minimum local fidelity of $99.10\%$ over all $2^{32}$ four-layer programs.
A shared resonator could mediate entangling gates between selected spins.}
\end{abstract}
\maketitle

\introrev{The time required for a layer of single-qubit gates depends on how many qubits we can address at once. For $N$ gates of duration $t_g$, parallel addressing reduces the illumination time from $Nt_g$ to $t_g$. The difficulty is to choose the gates independently under common illumination.}

\introrev{One may steer a beam from site to site \cite{xiagates,graham} or control several beams independently \cite{debnath}. In ion traps, de Clercq \emph{et al.}\ moved two ions through a beam at different speeds \cite{declercq}. Gutierrez \emph{et al.}\ set the local optical phase by displacing ions electrically between pulses \cite{gutierrez}. Local electric fields can drive spins in a magnetic field gradient \cite{srinivas} or move ions in a shared magnetic near field \cite{loschnauer}.}

\introrev{Stationary qubits can be addressed by local light shifts \cite{bornet} or different optical frequencies \cite{chen}. Wang \emph{et al.}\ proposed using common Raman beams and additional local beams to shift an intermediate level \cite{wang}. Can we electrically select a gate for each stationary spin without changing the incident pulse?}

\introrev{\bridgeedit{We do so by controlling the light scattered by two silver helices (Fig.~\ref{fig:lattice}). At the spin between them, the incident and scattered fields add coherently.} Two static voltages tune the quantum oscillators in the coatings, shifting the Fano dips in the local density of optical states (LDOS). The same interference changes the local amplitudes and phases of two common optical tones.}

\introrev{We can thus apply a Hadamard gate to one spin and a $T$ gate to another. Interchanging the voltage pairs interchanges the gates. The voltages determine which gate each spin performs. The common optical pulse determines when all gates begin and end.}

\introrev{Scattered light also reaches neighboring spins. In an eight-spin array we therefore test each gate for all 128 assignments at the other seven sites. In our calibrated model, the average gate fidelity exceeds $99\%$ at every spin in all 256 assignments. The eight gates take $2~\mu{\rm s}$ in parallel and $16~\mu{\rm s}$ in sequence.}

\onecolumngrid
\vspace{8pt plus 2pt minus 3pt}
\noindent\begin{minipage}[b]{\textwidth}
\centering
\includegraphics[width=.815\textwidth]{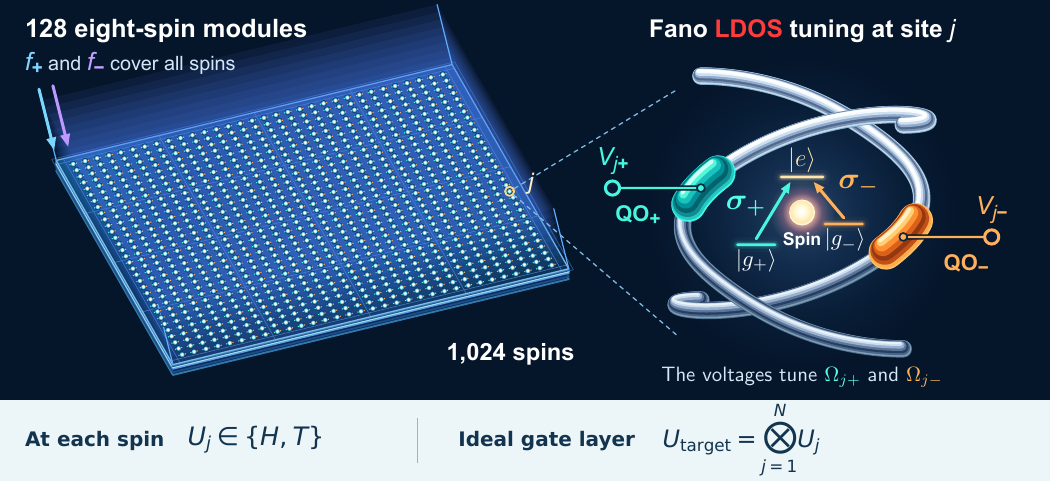}
\makeatletter\def\@captype{figure}\makeatother
\caption{\label{fig:lattice}{Global light, local voltages. \layeredit{All $N$ gates run in parallel, taking the same illumination time $t_g$ as one gate.} \figrev{Two phase-locked tones illuminate 128 eight-spin modules. At site $j$, the voltages $V_{j\pm}$ shift the coating resonances. Fano interference tunes the projected local density of optical states (LDOS) and the Rabi frequencies $\Omega_{j\pm}$. We select $H$ or $T$ before illumination. The gaps between modules are compressed. We test one module on resonance and two full-array patterns with a separate detuned pulse.}}}
\end{minipage}\par
\vfill\newpage
\noindent\begin{minipage}[b]{\textwidth}
\makeatletter\def\@captype{figure}\makeatother
\centering
\includegraphics[width=.927\textwidth]{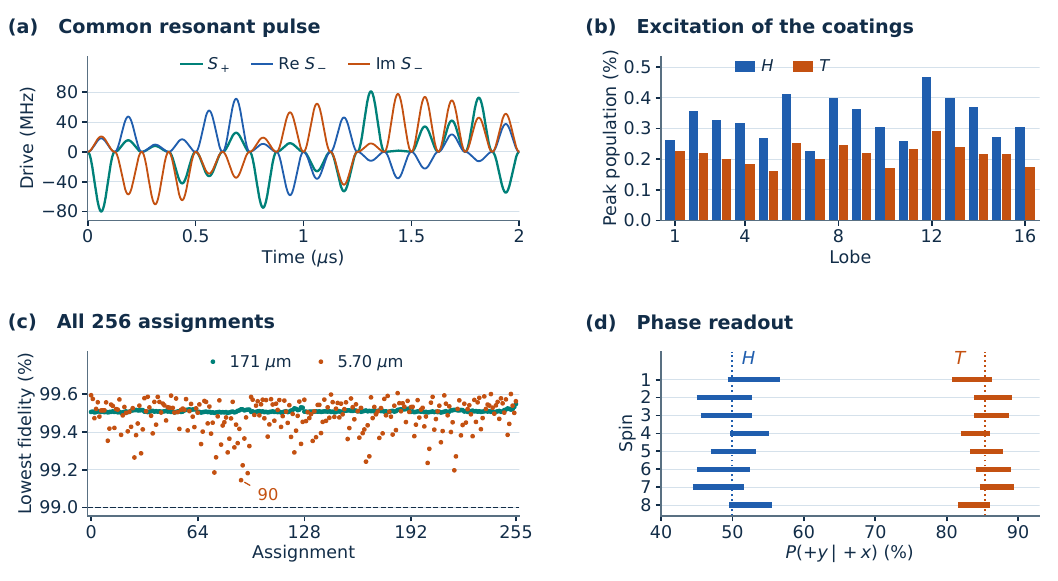}
\caption{\label{fig:res}{One resonant pulse for all 256 assignments. (a) Signed amplitude of the first incident tone and the two quadratures of the second, in Rabi-frequency units. (b) Largest excited fraction of the coating at the peak of each lobe in an isolated dimer. (c) Lowest single-spin average gate fidelity in each assignment including slow noise. The horizontal line marks $99\%$. Bit $j-1$ of the assignment selects $H$ (0) or $T$ (1) at spin $j$. (d) For a spin initially in $\ket{+x}$, the bars give the ranges of the probability to find it in $\ket{+y}$ at $5.70~\mu{\rm m}$ spacing. They include all 128 choices of the other seven instructions and the uncertainty from discarded outcomes. Dotted lines give the ideal values.}}
\end{minipage}\par\vspace{9pt}
\twocolumngrid

\begin{figure*}[t]
\centering
\includegraphics[width=.997\textwidth]{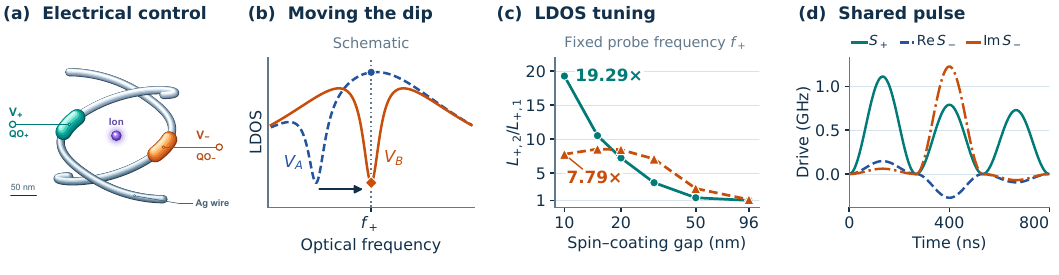}
\caption{\label{fig:site}\newtext{Electrical tuning of the LDOS by Fano interference. \moved{(a) Two voltages tune the coatings of a spiral pair. The gate calculations use the spin at the center. (b) Moving the Fano dip onto the fixed spin line $f_+$ reduces the plasmonic LDOS (schematic). (c) At each fixed gap we lower $\delta_+$ from $+350$ GHz (1) to $-103.29$ GHz (2) while holding $\delta_-$ fixed. Circles and triangles show the ratio of the two projected LDOS values at $f_+$ for two discretizations. The spin is at the center for a gap of 96 nm.} (d) Common pulse for the direct rotations in Fig.~\ref{fig:direct}. Both voltages stay fixed for all three lobes.}}
\end{figure*}

\added{\emph{How do we tune the LDOS?}---Two oppositely wound silver helices surround each spin (mean radius 112 nm, pitch 220 nm). Their 8-nm coatings contain quantum oscillators (QOs) [Fig.~\ref{fig:site}(a)].}

\added{The spin dipole excites a broad plasmon of the wire, which in turn polarizes the QOs. Near their narrow resonance the QOs radiate a field opposing the plasmon drive \cite{asif}. This interference opens a dip in the plasmonic LDOS. Polat \emph{et al.}\ used this effect to control the decay of a molecule near a metal shell \cite{polat}.}

\added{Voltage $V_s$ tunes the QO level spacing $hf_{d,s}(V_s)$ in coating $s=\pm$. Moving the dip onto the fixed spin line reduces the plasmon contribution to decay. Moving it away restores this contribution [Fig.~\ref{fig:site}(b)].}

\added{The power supplied by a dipole of polarization $s$ at site $j$ relative to that in the host gives the projected LDOS $L_{js}=P_{js}/P_s^{\rm host}$, including absorption. At fixed $f_\pm=c/(\fresh{984.50}~\mathrm{nm})\pm100~\mathrm{GHz}$ we tune $\delta_s=f_{d,s}(V_s)-f_s$. \moved{How large is the effect? For a spin held 10 nm from the $+$ coating of an isolated dimer, tuning this coating alone gives a 19.29-fold increase in $L_+$ (7.36 to 142.02). A second discretization gives a 7.79-fold increase (15.42 to 120.20) [Fig.~\ref{fig:site}(c)]. The precise factor has yet to converge \cite{sm}. All gates use centered spins.}}

\added{\emph{How does a spin select its gate?}---The same interference alters the driven field, whose phase requires a separate calculation \cite{bedingfield}. We solve the Maxwell volume-integral equation for two rows of four dimers with bulk silver \cite{jc} in a host of \fresh{index 1.80.} Let $\ket0=\ket{g_+}$ and $\ket1=\ket{g_-}$ couple to $\ket e$. Projecting the local field of plane wave $\nu$ onto transition $s$ gives $a^{(j)}_{s\nu}$ \cite{sm}. Then}
\begin{equation}
 \frac{\Omega_{js}(t)}{2\pi}=\sum_{\nu=\pm}
 \underbrace{a^{(j)}_{s\nu}(\mathbf V{,t})}_{\text{local response}}\,
 \underbrace{g(u)S_{\nu,k}}_{\text{shared envelope}}\,
 e^{2\pi i(f_s-f_\nu)t}.
 \label{eq:four}
\end{equation}
\added{In each lobe $k$ of Figs.~2--4, $g(u)=\sqrt{8/3}\sin^2(\pi u)$, $0\leq u\leq1$. To separate the two controls, take a linear coating and omit the cross drives. For $\Omega_{j-}\ne0$ we obtain}
{\added{\[
 \frac{\Omega_{j+}(t)}{\Omega_{j-}(t)}
 \simeq
 \underbrace{\frac{a^{(j)}_{++}(\mathbf V)}{a^{(j)}_{--}(\mathbf V)}}_{\text{electrically set}}\times
 \underbrace{\frac{S_{+,k}}{S_{-,k}}}_{\text{common to all spins}} .
\]}}
\added{At fixed illumination the first factor sets the relative amplitude and phase at spin $j$. The second varies from lobe to lobe. The voltages $\mathbf V$ stay fixed. Scattering couples the sites, and coating excitation can change the response during a lobe. We retain both tones on both transitions in}
\begin{equation}
 \frac{H_j}{\hbar}=\Delta\ket e\bra e+
 \frac{1}{2}\sum_{s=\pm}
 \left(\Omega_{js}\ket e\bra{g_s}+\mathrm{H.c.}\right),
 \label{eq:H}
\end{equation}
\added{where $\Delta=\omega_{es}-2\pi f_s$. We include spontaneous decay.}

{\emph{Can the coatings remain weakly excited?}---A narrow resonance is useful for controlling the field. It can also absorb enough light to invalidate a linear calculation. In our detuned example at $5.70~\mu{\rm m}$ spacing even a reduction of the peak intensity to $12.01~\mathrm{MW/cm^2}$ leaves too few independent two-level centers to account for the absorption at a density of $1~\mathrm{nm}^{-3}$ and a mean excitation of $1\%$ \cite{sm}.}

{We therefore take the two spin transitions to be resonant with their respective tones, $\Delta=0$, and match each incident polarization to the corresponding transition dipole. The QOs themselves remain detuned. For a Hadamard gate $H=(X+Z)/\sqrt{2}$ and a phase gate $T=\mathrm{diag}(1,e^{i\pi/4})$, we choose}
\begin{equation}
{\begin{aligned}
(\delta_+,\delta_-)_H&=(+240,-200)~{\rm GHz},\\
(\delta_+,\delta_-)_T&=(-400,+400)~{\rm GHz}.
\end{aligned}}\label{eq:pair}
\end{equation}
{Here $X,Y,Z$ are the Pauli matrices. These two pairs serve every spin. We choose the amplitudes and phases of 16 lobes of 125 ns each using the responses at two spacings, $5.70$ and $171~\mu{\rm m}$. The peak incident intensity is now $\fresh{209.47~\mathrm{kW/cm^2}}$, a reduction by a factor of \fresh{57.34}.}

{We calculate the excited fraction $p$ in each coating cell of a single dimer, reducing its susceptibility by the population difference $1-2p$ and solving again for the field. For a population relaxation time of 2 ns and a density of $1~\mathrm{nm}^{-3}$ the largest $p$ at the lobe maxima is $0.47\%$ [Fig.~\ref{fig:res}(b)]. We add the resulting local change of the complex coupling to the linear eight-site solution. Scattering between dimers and decay rates are retained at their linear values. A material with this density, linewidth, tuning range and relaxation time remains to be identified \cite{sm}.}

{\emph{Can we choose the gates independently?}---We test all $2^8$ choices of $H$ and $T$ without any further adjustment.} We count an emission or residual excitation as a failure. If $K$ is the logical block of the no-emission propagator, the contribution retained for a target $U$ is
\begin{equation}
 F(U,K)=\frac{\tr(K^\dagger K)+|\tr(U^\dagger K)|^2}{6}.
 \label{eq:average}
\end{equation}
{We average over Gaussian spin-frequency noise of rms width $27.65$ kHz and correlation time $190~\mu{\rm s}$. We require the average gate fidelity to exceed $99\%$ for each spin in each assignment.}

{All 256 assignments pass in the calibrated model [Fig.~\ref{fig:res}(c)]. The lowest scores are $\fresh{99.15}\%$ and $\fresh{99.50}\%$ for spacings of $5.70$ and $171~\mu{\rm m}$, respectively, using a slow-noise estimate. Propagating the time-dependent noise gives $\fresh{99.17}\%$ and $\fresh{99.52}\%$. At the smaller spacing the corresponding minimum contribution to the average fidelity of the entire eight-spin operation is $94.46\%$.}

{At $5.70~\mu{\rm m}$ we start in $\ket0^{\otimes 8}$ and change one $H$ to $T$. In all $8\times128$ comparisons the probability of finding $\ket1$ decreases by at least 46.33 percentage points at the selected spin. It changes by at most 1.02 points at any other spin. Varying all seven other instructions together at fixed local gate gives a span of at most 3.21 points.}

How do we distinguish $T$ from doing nothing? Both leave $\ket0$ unchanged. Instead prepare $\ket{+x}=(\ket0+\ket1)/\sqrt2$ and project onto $\ket{+y}=(\ket0+i\ket1)/\sqrt2$. The ideal probability is $1/2$ for $H$ or the identity and $(2+\sqrt2)/4$ for $T$. {Even the smallest calculated probability for $T$ exceeds the largest for $H$ by at least 24.19 percentage points [Fig.~\ref{fig:res}(d)].}

{\emph{How accurately must the field be set?}---\rev{Small differences in coupling accumulate over many Rabi cycles.} \rev{For the pulse of Fig.~\ref{fig:res} at $5.70~\mu{\rm m}$ all assignments still pass} for a common field-amplitude error up to $\pm\fresh{75~\mathrm{ppm}}$ in the calibrated model. \rev{At $\pm\fresh{100~\mathrm{ppm}}$ either sign gives a failure. With the settings fixed, none of five additional spatial discretizations passes all 256 assignments in the linear model \cite{sm}.}}

\begin{figure*}[t]
\centering
\includegraphics[width=.945\textwidth]{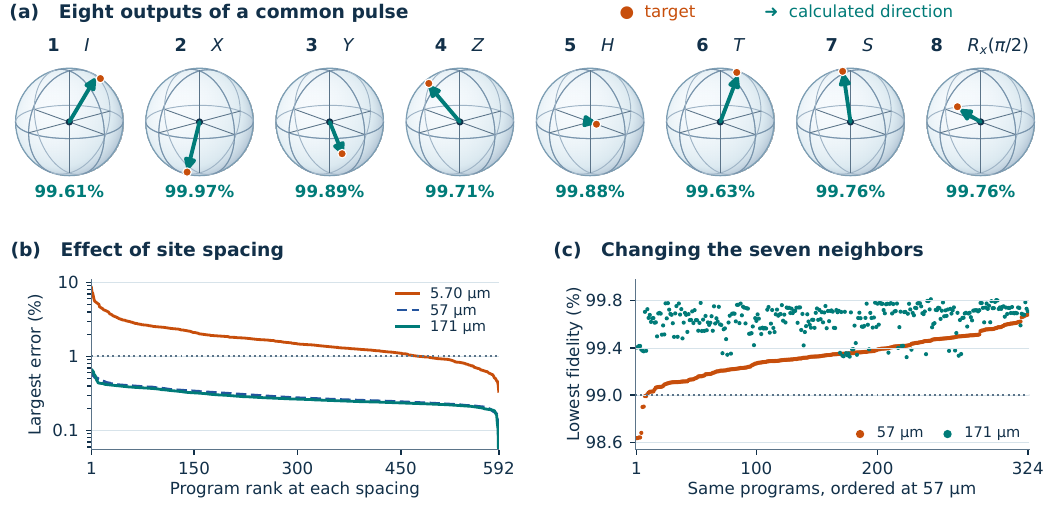}
\caption{\label{fig:direct}{Eight direct rotations with the $\fresh{0.80~\mu}{\rm s}$ pulse of \newtext{Fig.~\ref{fig:site}(d).}} (a) At $171~\mu{\rm m}$ spacing, for the same initial Bloch vector $(1,2,3)/\sqrt{14}$, the arrows show the calculated output directions at zero spin offset. Dots give the ideal outputs. The percentages below the spheres are gate fidelities averaged over inputs with slow noise, with no normalization for survival. (b) Largest single-spin error $100(1-F)$ in each of the same 592 programs, ranked separately at each spacing. (c) We choose the seven other gates to disturb a given gate at $57~\mu{\rm m}$. Each vertical pair compares the same eight targets at two spacings, with a separate calibration at each. Nine of these 324 assignments fall below the dotted line at $57~\mu{\rm m}$. All pass at $171~\mu{\rm m}$.}
\end{figure*}

\rev{\emph{Can we change the gates from one pulse to the next?}---Together, $H$ and $T$ form a universal single-qubit gate set \cite{boykin}. Two exposures can give $H^2=I$ at one spin and $T^2=S$ at another. Yet at $5.70~\mu{\rm m}$ only 18,024 of the 65,536 ordered pairs of assignments pass our $99\%$ test when we repeat the pulse of Fig.~\ref{fig:res}.}

\rev{We keep the two pairs in Eq.~(\ref{eq:pair}) and optimize a second $2~\mu{\rm s}$ waveform for successive gates. We change only the electrical instructions between exposures. With continuous spin noise the lowest local fidelity over all $2^{24}$ three-layer programs is $\fresh{99.18}\%$ at $5.70~\mu{\rm m}$. Over all $2^{32}$ four-layer programs it is $\fresh{98.86}\%$ at $5.70~\mu{\rm m}$ and $\fresh{99.10}\%$ at $171~\mu{\rm m}$. The four exposures take $8~\mu{\rm s}$.}

\rev{The new waveform has 20 lobes. The peak intensity rises to $\fresh{863.10~{\rm kW/cm^2}}$ and the largest coating excitation to $1.64\%$. We carry the excited-state amplitude and spin noise from one layer to the next and assume instantaneous switching of the voltages (Sec.~S13 \cite{sm}).}

\rev{\emph{Can we approximate arbitrary rotations in one exposure?}---We now use a linear coating model and the $\fresh{0.80~\mu}{\rm s}$ pulse of \newtext{Fig.~\ref{fig:site}(d)}. We set $\Delta/(2\pi)=150~\mathrm{MHz}$ and use the polarizations of Sec.~S1 \cite{sm}. For large detuning and one tone per transition the Raman matrix element is $-\hbar\Omega_{j+}^*\Omega_{j-}/(4\Delta)$. Its phase sets the azimuth of the rotation axis. We use Eq.~(\ref{eq:H}) in the calculations. We change the relative optical phase when the fields vanish between lobes. The two voltages remain fixed. Figure~\ref{fig:direct}(a) shows the outputs for}
\begin{equation}
 I,\quad X,\quad Y,\quad Z,\quad H,\quad T,\quad S,\quad R_x(\pi/2).
 \label{eq:example}
\end{equation}
\rev{Here $R_x(\theta)=e^{-i\theta X/2}$. Even the first spin sees all three lobes and returns close to its input. The lowest average gate fidelity is $\fresh{99.61}\%$ including slow noise.}

Up to an overall phase we may write
\begin{equation}
 U(q)=q_0 I+i(q_xX+q_yY+q_zZ),\qquad q\cdot q=1.
\end{equation}
A smooth response to two static voltages has at most two independent tangent directions. It cannot trace out the entire three-dimensional rotation group exactly. The question at finite accuracy is different. Can we find at least one voltage pair close enough to each desired rotation?

{For an isolated dimer we divide the rotation space into cells and assign a voltage pair to each. The angular extent of a cell bounds the error within it \cite{sm}. At zero spin offset we obtain a lower bound of $\fresh{99.02}\%$ on the input-averaged fidelity over the whole space in two separately calibrated models. Both assume a linear response at the required intensity.}

\begin{figure*}[t]
\centering
\includegraphics[width=.960\textwidth]{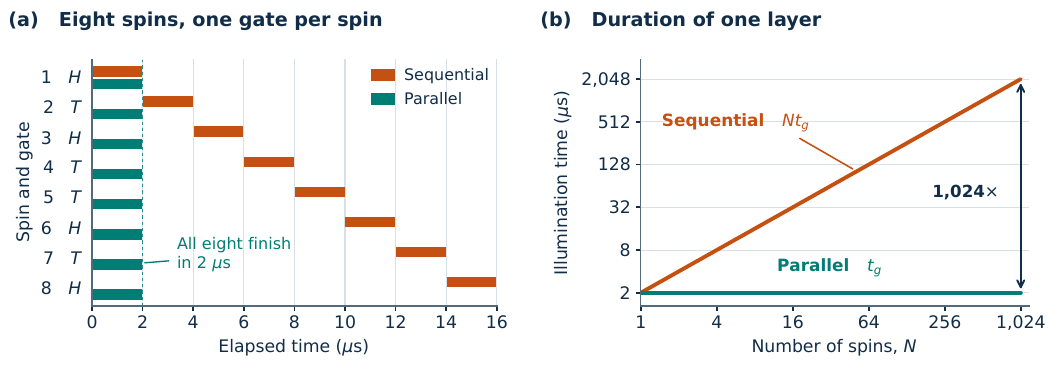}
\caption{\label{fig:timing}{Illumination time for one layer of gates. (a) In assignment 90 the orange bars give the successive intervals for site-by-site addressing. The green bars give the simultaneous intervals under the common pulse. (b) The lines give $Nt_g$ and $t_g$ for $t_g=2~\mu{\rm s}$ on logarithmic axes. They count exposures assuming that the local intensity and calibrated response are maintained as $N$ increases.}}
\end{figure*}

\emph{What changes in an array?}---\newtext{At $171~\mu{\rm m}$ we switch between two rotations at spin 6 under the same pulse [Fig.~\ref{fig:site}(d)]. For all 128 choices of the seven accompanying rotations, $L_+$ falls by $5.98\%$, $L_-$ rises by $4.17\%$, and the phase of $a_{++}/a_{--}$ \fresh{changes by $56.07^\circ$ to $56.15^\circ$} (Sec.~S14 \cite{sm}).}

\newtext{We calibrate in the mean field of the neighbors and recalculate the fields for each assignment.}

{We draw 256 sets of eight random rotations and reshuffle the instructions at each site separately. Each target keeps its two settings as the seven accompanying gates change. With 16 patterns of standard gates and 64 sets of rotations about $z$, we have 592 programs. At $5.70~\mu{\rm m}$ only 115 pass. At both larger spacings all 592 pass [Fig.~\ref{fig:direct}(b)].}

{Can we make a gate fail by changing its neighbors? At $57~\mu{\rm m}$ the nominal fidelity of spin 7 falls from $\fresh{99.47}\%$ to $\fresh{98.66}\%$ in one such test [Fig.~\ref{fig:direct}(c)]. At $171~\mu{\rm m}$ random reshuffling changes the nominal fidelity by at most \fresh{0.09} percentage points. Including targeted tests, the two calibrations give minima of $\fresh{99.21}\%$ and $\fresh{99.26}\%$ with slow noise over 1,797 and 1,771 assignments, respectively. These tests sample only part of the eight-spin rotation space.}

\emph{What scales with $N$?}---{Suppose we program the eight spins to perform, in order, $H,T,H,T,T,H,T,H$. If we address them in this order, spin 8 must wait $14~\mu{\rm s}$ before its gate begins. With the two voltages at each site already set, spin 8 starts and finishes together with spin 1 [Fig.~\ref{fig:timing}(a)]. Interchanging the instructions changes neither the pulse nor its duration.}

{Let $P$ be the number of spins that can be addressed independently at a time. For gates of equal duration $t_g$, the illumination time for one layer is}
\begin{equation}
{t_{\rm layer}=\left\lceil N/P\right\rceil t_g .}
\label{eq:time}
\end{equation}
{\rev{For 1,024 spins with $t_g=2~\mu{\rm s}$, sequential addressing takes \fresh{$2{,}048~\mu{\rm s}$}. With $P=N$ one exposure still lasts $2~\mu{\rm s}$ [Fig.~\ref{fig:timing}(b)]. Independently operated beams can give the same timing advantage.}}

\rev{For $L$ layers the illumination time is $L t_{\rm layer}$. For example, the gates in Eq.~(\ref{eq:example}) can also be composed in ten $H/T$ layers. With the second resonant waveform this takes $20~\mu{\rm s}$ and the lowest local fidelity at $5.70~\mu{\rm m}$ is $97.74\%$ (Secs.~S8 and S13 \cite{sm}). More accurate synthesis can require more layers. The timing excludes voltage loading and settling, initialization and readout.}

{Can we maintain the same fidelity as we add spins?} For the 1,024 spins in Fig.~\ref{fig:lattice} we calculate two patterns using a detuned reference pulse in the linear model. {Each pattern comprises 128 eight-spin modules. The two patterns together contain every eight-bit assignment once.} \fresh{In both patterns the lowest local average with slow noise rounds to $99.90\%$.} Even at zero spin offset the no-emission contribution to the average fidelity of the entire register can be as low as $78.22\%$ (Sec.~S8 \cite{sm}). These examples do not establish the fidelity of arbitrary assignments as $N$ increases.

{Keeping the illumination time fixed also has an energy cost. At fixed fluence the incident energy grows with the illuminated area. For the detuned example, a fluence of $5.62~{\rm J/cm^2}$ over the $11.68\times12.50~{\rm mm}^2$ array requires about \fresh{$8.21$} J. The lower-intensity resonant result of Fig.~\ref{fig:res} concerns one eight-spin module.}

We take lifetime and noise scales from $^{171}\mathrm{Yb}^{3+}$ in $\mathrm{YVO}_4$ \cite{ybbranch,ybspin,kindemthesis}. {We use a model emitter. The assumed 200-GHz splitting and the electrically tunable coating would have to be realized together.}

\added{By tuning Fano interference electrically we select how each stationary spin couples to the same two optical tones. With the calibrated responses maintained, the $N$ gates take the illumination time of one. For fixed instructions the spin evolution factorizes in our model.} To entangle selected spins one could couple them to a shared degree of freedom, such as collective motion \cite{lu} or a common resonator \cite{royer,ruskov}. This extension requires a spin--spin interaction beyond the local optical Hamiltonians.

\emph{Data availability.}---The accompanying files give the electrical settings, incident waveforms, optical response data, logical maps and verification scripts.

{\small\emph{AI use disclosure.}---OpenAI Codex \thisedit{and OpenAI \mbox{GPT-6.3 Astra}} assisted with modeling, calculations, analysis, figures and writing. Anthropic Claude \thisedit{\mbox{Fable 5.2}} assisted with text and a figure in an earlier version.\par}

\end{document}